\documentclass[11pt]{article}
\usepackage[preprint]{acl}
\usepackage{times}
\usepackage{latexsym}
\usepackage[T1]{fontenc}
\usepackage[utf8]{inputenc}
\usepackage{microtype}
\usepackage{inconsolata}
\usepackage{graphicx}
\usepackage{booktabs}
\usepackage{amsmath,amssymb}
\usepackage{array}
\usepackage{multirow}
\usepackage{xcolor}
\definecolor{MyGOBlue}{HTML}{86AFCA}
\definecolor{MyGOSky}{HTML}{ADD0E1}
\definecolor{MyGOPink}{HTML}{E8ABB9}
\definecolor{MyGOGreen}{HTML}{AAD1B8}
\definecolor{MyGOGold}{HTML}{EDD197}
\definecolor{MyGOViolet}{HTML}{B7ADDA}
\colorlet{PaperAccent}{MyGOBlue!65!black}
\newcommand{\tablebest}[1]{\textbf{#1}}
\colorlet{RefTint}{black!4}
\colorlet{AcousticTint}{MyGOGold!24}
\colorlet{SSLTint}{MyGOGreen!22}
\colorlet{SingleTint}{MyGOPink!16}
\colorlet{PairTint}{MyGOViolet!18}
\colorlet{FullTint}{MyGOBlue!23}
\makeatletter
\newcommand{\tblshade}[3][0pt]{\rlap{\hspace{#1}\color{#2}%
  \rule[-\dp\@arstrutbox]{\dimexpr#3-#1\relax}{\dimexpr\ht\@arstrutbox+\dp\@arstrutbox\relax}}}
\makeatother
\ifdefined\XeTeXversion
  \ifdefined\thelinenumber
    \let\ReviewLineNumber\thelinenumber
    \renewcommand{\thelinenumber}{\ReviewLineNumber}
  \fi
\fi

\newcommand{\E}{\mathbb{E}}

\title{RAESep: Shaping Latent Representations for Language-Queried Target Sound Extraction}
\author{
  Hao Ma$^{1,2}$\thanks{Work done during an internship at TeleAI.} \quad
  Xiao-Lei Zhang$^{2}$ \quad
  Xuelong Li$^{2}$\thanks{Corresponding author.} \\
  $^{1}$School of Marine Science and Technology, Northwestern Polytechnical University, \\
  Shaanxi, China \\
  $^{2}$Institute of Artificial Intelligence, China Telecom (TeleAI) \\
  \small\texttt{mahao2000818@hotmail.com, xiaolei.zhang@nwpu.edu.cn, xuelong\_li@ieee.org}
}
\begin{document}
\maketitle
\begin{abstract}
Language-queried target sound extraction aims to recover the sound specified by a natural language query from an audio mixture. Most prior work has focused on separator design, leaving the role of audio representations less explored. We find that, under the same separator architecture, three representative self-supervised audio representations consistently outperform magnitude spectra in extraction despite higher reconstruction errors. To understand this discrepancy, we examine how well these representations capture sound events, align with natural language descriptions, and support target extraction with a lightweight separator. All three learned representations outperform magnitude spectra on each diagnostic. These findings motivate RAESep, which combines a constrained representation autoencoder (C-RAE) with a flow-matching separator. We train the C-RAE by augmenting reconstruction with three auxiliary objectives: audio feature distillation, caption alignment, and auxiliary target extraction. The resulting C-RAE encodes 32~kHz audio at a low frame rate of 12.5~Hz. RAESep substantially outperforms the purely acoustic autoencoder baseline and several existing methods across five datasets. Audio examples are available at {\urlstyle{same}\url{https://aisaka0v0.github.io/RAESep_demo/}}.
\end{abstract}
\section{Introduction}

Audio source separation has its roots in the classic cocktail party problem, where a listener attends to a particular speaker amid competing voices and background noise~\citep{wang2018supervised}. Universal sound separation aims to recover individual sounds from mixtures of arbitrary sound types~\citep{kavalerov2019}. In language-queried target sound extraction, a listener specifies the sound of interest through a natural-language description. Recent work has focused primarily on separator design. Discriminative models use the query to estimate a time-frequency mask over the mixture spectrogram or directly the clean target~\citep{clipsep,audiosep,spatial_query_tse}, while generative models use it to resynthesize the target sound~\citep{flowsep,samaudio}. Comparatively less attention has been paid to the audio representations underlying these systems.

\begin{figure}[t]
    \centering
    \includegraphics[width=\columnwidth]{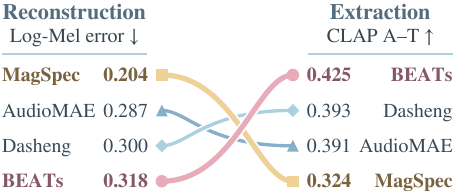}
    \caption{Reconstruction error and query similarity (CLAP A-T) on AudioCaps.}
    \label{fig:reconstruction-extraction}
\end{figure}

A natural criterion for evaluating an audio representation is its reconstruction fidelity. However, the ability to faithfully reconstruct a sound from its own features does not necessarily indicate how easily a language-conditioned separator can infer those features from a mixture (Figure~\ref{fig:reconstruction-extraction}). Recent advances in image generation have shown that pretrained semantic features can facilitate latent diffusion, either by directly serving as the latent representation~\citep{representation_rae} or by guiding autoencoder training~\citep{vavae,pae}. Similar efforts in audio generation have explored semantic supervision to balance acoustic fidelity and generative modeling efficiency~\citep{semanticvae,losatok}. In sound extraction, pretrained representations have also proven beneficial for both mixture encoding and target generation~\citep{clapsep,flowsep2}. These findings motivate us to investigate which properties of audio representations facilitate extraction and how to explicitly optimize them for language-queried target sound extraction.

To study the role of the audio representation, we compare three representative self-supervised (SSL) audio representations~\citep{audiomae,beats,dasheng} with magnitude spectra under a common separator architecture and identical language conditioning. Magnitude spectra yield the lowest reconstruction error yet the poorest extraction performance on both validation sets. To understand this gap, we probe the frozen features. All three learned representations outperform magnitude spectra on local sound event recognition, source caption retrieval and target extraction with a lightweight separator. We therefore seek a compact representation that preserves acoustic detail for reconstruction while making the target easier to identify and recover from a mixture.

To this end, we introduce RAESep, which combines a constrained representation autoencoder (C-RAE) with a flow-matching separator based on MMDiT~\citep{mmdit}. We combine audio feature distillation with task-specific language supervision through three auxiliary objectives alongside reconstruction. Distillation transfers semantic knowledge from a pretrained audio encoder while allowing the C-RAE to operate at half its frame rate. Caption alignment associates mixture representations with descriptions of their constituent sources, while auxiliary target extraction encourages the encoder to preserve information needed to recover each described source. The resulting C-RAE encodes 32~kHz audio at just 12.5 frames per second while preserving rich semantic cues for target sound extraction. RAESep consistently outperforms its purely acoustic counterpart and several existing methods across five benchmarks.

Our main contributions are as follows.
\begin{itemize}
    \setlength{\itemsep}{0pt}
    \setlength{\parskip}{0pt}
    \setlength{\parsep}{0pt}
    \item We show that semantic latent representation facilitates language-queried extraction even when reconstruction fidelity is lower.
    \item We introduce C-RAE, which integrates audio feature distillation and language supervision to learn compact representations tailored to language-queried extraction.
    \item RAESep outperforms the purely acoustic AE baseline and several existing methods across five test sets.
\end{itemize}
\section{Related Work}
\paragraph{Language-queried target sound extraction.}
Early approaches to language-queried target sound extraction typically estimate a time-frequency mask over the mixture spectrogram conditioned on a text query~\citep{clipsep,audiosep}. Advances in audio-language pretraining~\citep{clap} have enabled extraction without paired audio-text training data~\citep{parallel_free_tse}, while shared multimodal embedding spaces have extended this paradigm to diverse query modalities~\citep{omnisep,marssep}. More recently, generative approaches have formulated extraction as conditional generation in a latent space~\citep{flowsep,samaudio}. In this formulation, the audio representation serves both as the input to the separator and as the prediction target, making its choice particularly important for extraction.

\begin{table*}[t]
\centering\footnotesize
\setlength{\tabcolsep}{2pt}
\begin{tabular*}{\textwidth}{@{\extracolsep{\fill}}l*{5}{c}!{\hspace{8pt}}*{3}{c}!{\hspace{3pt}}*{3}{c}@{}}
\toprule
\multirow{3}{*}[-5pt]{Feature} & \multicolumn{5}{c}{Representation Diagnostics} & \multicolumn{6}{c}{Downstream Separation}\\
\cmidrule(lr{5pt}){2-6}\cmidrule(l{5pt}){7-12}
 & Recon. & D1 & \multicolumn{2}{c}{D2} & D3 & \multicolumn{3}{c}{AudioCaps} & \multicolumn{3}{c}{DCASE}\\
\cmidrule(lr){2-2}\cmidrule(lr){3-3}\cmidrule(lr){4-5}\cmidrule(lr{5pt}){6-6}\cmidrule(l{5pt}r){7-9}\cmidrule(l){10-12}
 & Dist.$\mkern1mu\downarrow$ & mAP$\mkern1mu\uparrow$ & Clean R@10$\mkern1mu\uparrow$ & Mix R@10$\mkern1mu\uparrow$ & Ovrl$\mkern1mu\uparrow$ & Ovrl$\mkern1mu\uparrow$ & A-A$\mkern1mu\uparrow$ & A-T$\mkern1mu\uparrow$ & Ovrl$\mkern1mu\uparrow$ & A-A$\mkern1mu\uparrow$ & A-T$\mkern1mu\uparrow$\\
\midrule
\tblshade{AcousticTint}{\linewidth}MagSpec & \tablebest{0.2041} & 19.64 & 17.17 & 7.58 & 2.1215 & 2.5897 & 0.6580 & 0.3243 & 2.6306 & 0.6213 & 0.2882\\
\addlinespace[2pt]
AudioMAE & \underline{0.2872} & 45.16 & 74.55 & 24.14 & 2.4191 & 3.0734 & 0.7872 & 0.3911 & 3.4242 & 0.7566 & 0.3599\\
BEATs & 0.3176 & \underline{48.49} & \tablebest{84.24} & \tablebest{32.53} & \tablebest{2.7744} & \tablebest{3.1358} & \tablebest{0.8348} & \tablebest{0.4253} & \underline{3.4451} & \tablebest{0.7831} & \tablebest{0.3786}\\
Dasheng & 0.3002 & \tablebest{51.09} & \underline{82.42} & \underline{29.80} & \underline{2.7003} & \underline{3.1158} & \underline{0.7916} & \underline{0.3928} & \tablebest{3.5893} & \underline{0.7608} & \underline{0.3643}\\
\bottomrule
\end{tabular*}
\caption{Validation results for frozen representations. Dist.\ is log-Mel distance. We report mAP and R@10 in percent. Ovrl is the overall SAM audio judge score. CLAP compares estimates with target recordings (A-A) and queries (A-T). Bold and underlining mark the best and second-best scores.}
\label{tab:ssl_comparison}
\end{table*}

\paragraph{Learning representations for generation.}
Latent diffusion models initially adopted autoencoders to reduce the computational cost of high-resolution image synthesis~\citep{ldm}. Subsequent studies have shown that representations optimized for reconstruction may be suboptimal for generation~\citep{vavae,pae}. To address this issue, recent approaches incorporate semantic knowledge by pairing pretrained encoders with learned decoders~\citep{representation_rae} or introducing semantic regularization during autoencoder training~\citep{vavae,pae}. Similar efforts in audio generation have demonstrated that semantic alignment can alleviate the trade-off between reconstruction quality and speech synthesis performance~\citep{semanticvae}. Audio-language distillation~\citep{saladvae} and multi-level semantic supervision~\citep{losatok} have further enabled compact representations that preserve both semantic and acoustic information. Beyond semantic supervision, auxiliary generative objectives have also been explored to improve the suitability of learned representations for downstream diffusion modeling~\citep{same}.

\paragraph{Audio representations for extraction.}
The benefits of pretrained audio representations have also been explored in language-queried extraction. Pretrained audio-language models provide effective initialization for mixture encoders~\citep{clapsep}. Hierarchical approaches exploit the complementary information captured by global semantic embeddings and local time-frequency features~\citep{hsmtss}. In generative extraction, recent work has investigated both semantic alignment of intermediate separator features and direct generation in pretrained audio feature spaces~\citep{flowsep2}. These studies primarily explore how existing representations can be exploited for extraction. How to explicitly shape the representation itself for this task remains less understood. We investigate which properties of pretrained audio representations facilitate extraction and how to incorporate task-specific supervision into audio autoencoder training.

\section{Diagnosing Audio Representations}
\label{sec:representation-study}

Let $s$ be a target recording, $q$ its description and $x$ a mixture containing $s$. Given an encoder $E$, a decoder $D$ and a separator $F$, we compare two estimates of $s$:
\begin{align}
 \tilde s &= D(E(s)), & &\text{reconstruction}, \nonumber\\
 \hat s &= D(F(E(x),q)), & &\text{extraction}. \label{eq:paths}
\end{align}
For a given representation, both paths use the same decoder. Reconstruction tests how accurately it can reproduce the sound from its encoded features. Extraction also requires the separator to predict those features from the mixture and the query.

\paragraph{Comparison protocol.}
We compare magnitude spectra (MagSpec) with frozen features from AudioMAE~\citep{audiomae}, BEATs~\citep{beats} and Dasheng~\citep{dasheng}. For each representation, we train a flow-matching (FM) separator for 200k updates. The separators share the same backbone architecture and language conditioning but use separately trained decoders (Appendix~\ref{app:architecture}). We measure reconstruction error at 16~kHz on 495 clean AudioCaps clips. For extraction, we use 495 AudioCaps and 3,000 DCASE Task~9 validation mixtures. As shown in Table~\ref{tab:ssl_comparison}, MagSpec achieves the lowest log-Mel error. On both validation sets, however, each learned representation yields higher similarity to the target recording and to the query~\citep{clap}, as well as higher perceptual scores from SAM audio judge (SAJ)~\citep{judge}.

On AudioCaps, the ranking by query similarity exactly reverses the ranking by reconstruction fidelity (Figure~\ref{fig:reconstruction-extraction}). BEATs has the highest reconstruction error but yields the highest target and query similarity on both sets. To investigate what changes across representations, we freeze the encoders and ask what a linear readout can recognize and what a small separator can recover. Appendix~\ref{app:diagnostic-splits} details the protocol. Specifically, we probe each representation for the following three properties.

\paragraph{D1. Local event discriminability.}
We fit a linear classifier to identify the sound events active in each short time window of AudioSet Strong~\citep{audiosetstrong}. The classifier sees only the features averaged over that window, although the encoder can draw on the surrounding audio. All three learned representations more than double the mean average precision (mAP) of MagSpec.

\paragraph{D2. Semantic readout.}
Event labels capture only part of what a listener can describe. We therefore fit a linear map from pooled audio features to caption embeddings on clean recordings. We use the same map to retrieve captions for clean recordings and mixtures on AudioCaps validation. A source counts as retrieved if one of its descriptions appears in the top 10. BEATs leads in both settings. Even on mixtures, all three learned representations retrieve source descriptions more often than MagSpec does on clean recordings.

\begin{figure*}[t]
 \centering
 \includegraphics[width=\textwidth]{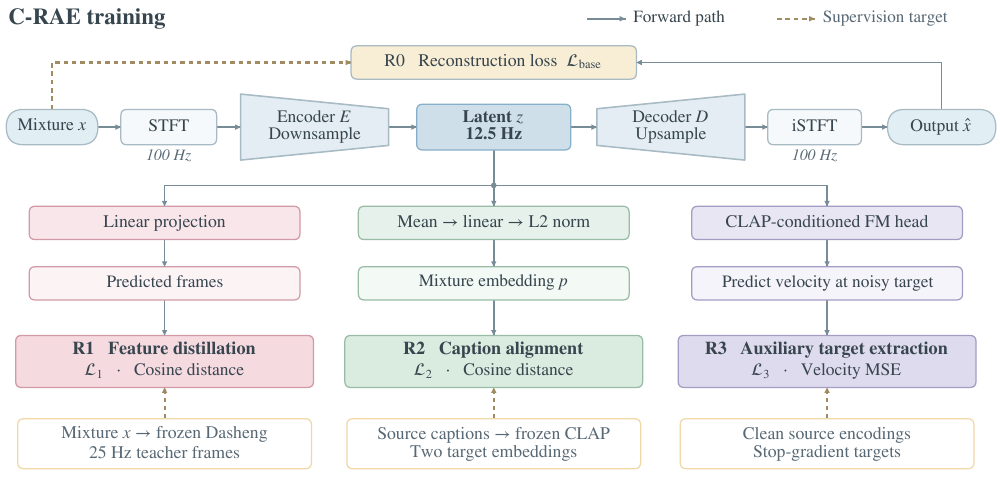}
 \caption{Training the C-RAE with reconstruction and three auxiliary objectives.}
 \label{fig:framework}
\end{figure*}

\paragraph{D3. Task affinity.}
To further test how readily a separator can recover the queried sound from each representation, we train a small diagnostic conditional FM separator on AudioCaps. On the validation split, the diagnostic and downstream separators rank all four representations in the same order by overall SAJ score, with learned representations substantially outperforming MagSpec.

All three SSL encoders were pretrained on audio alone, yet outperform MagSpec on all three diagnostics. We therefore investigate how much of this advantage a compact autoencoder can retain through distillation and whether learning from source descriptions can further improve extraction.
\section{RAESep}
\label{sec:method}

We now introduce RAESep, a two-stage framework for language-queried target sound extraction. We first train a constrained representation autoencoder (C-RAE) by augmenting reconstruction with audio feature distillation, caption alignment, and auxiliary target extraction. The C-RAE encodes 32~kHz audio at 12.5~Hz, halving the sequence length relative to the teacher. We then freeze the C-RAE and train a flow-matching separator to generate target latents conditioned on the mixture latents and a text query.

\subsection{Learning the Audio Representation}
We form a mixture $x$ from two captioned recordings $a$ and $b$, each of which may contain multiple sound events. The encoder maps $x$ to a sequence of latent tokens $z=E(x)$. All variants learn to reconstruct $x$ from $z$. To encourage representations suited to extraction, we augment reconstruction with three auxiliary objectives (Figure~\ref{fig:framework}).

\begin{figure*}[t]
 \centering
 \includegraphics[width=\textwidth]{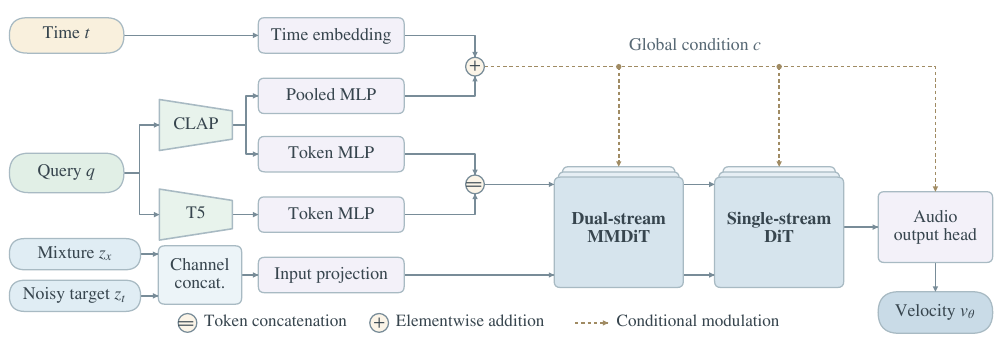}
 \caption{The flow-matching separator conditions target generation on the mixture and text query.}
 \label{fig:mmdit}
\end{figure*}

\paragraph{Reconstruction.}
The decoder reconstructs the waveform as $\hat{x}=D(z)$. Following DAC~\citep{dac}, we combine multi-scale log-Mel, feature matching and adversarial losses
\begin{equation}
    \mathcal{L}_{\mathrm{base}} =
    15\mathcal{L}_{\mathrm{mel}} +
    2\mathcal{L}_{\mathrm{feat}} +
    \mathcal{L}_{\mathrm{adv}}.
\end{equation}
The reconstruction loss measures the $\ell_1$ distance between the log-Mel spectrograms of $x$ and $\hat{x}$ at multiple temporal resolutions. The feature matching and adversarial losses use a multi-period discriminator~\citep[MPD,][]{hifigan} and a multi-resolution discriminator~\citep[MRD,][]{univnet}. R0 uses this objective alone.

\paragraph{R1. Audio feature distillation.}
Our teacher is Dasheng~\citep{dasheng}, the encoder with the highest event mAP in Table~\ref{tab:ssl_comparison}. Let $h_j(x)$ denote its $j$th feature frame for the mixture $x$. At 25~Hz the teacher produces two frames for each 12.5~Hz mixture token. A linear readout predicts both frames,
\begin{equation}
\label{eq:r1-readout}
 [\hat h_{2n-1}\,;\,\hat h_{2n}]=W_1z_n+b_1 .
\end{equation}
We minimize the framewise cosine loss
\begin{equation}
\label{eq:r1}
 \mathcal L_1=\E_{x,j}\big[1-\cos(\hat h_j,h_j(x))\big],
\end{equation}
where $j$ is uniform over the valid teacher frame indices for each mixture $x$. The autoencoder trained with reconstruction and R1 serves as our audio-only reference for assessing the contribution of language.

\paragraph{R2. Caption alignment.}
While R1 transfers semantic knowledge from an audio-only teacher, R2 introduces explicit language supervision to encourage the encoder to capture the semantic content of individual sources within a mixture. Since both source captions describe sounds present in the mixture, we maximize the average cosine similarity between the mixture embedding and the two caption embeddings. Specifically, we apply temporal average pooling to \(z\), followed by a linear projection and \(\ell_2\) normalization, to obtain the mixture embedding \(p\). Given the normalized caption embeddings \(q_a\) and \(q_b\) from a frozen CLAP text encoder~\citep{clap}, the alignment loss is defined as
\begin{equation}
\label{eq:r2}
\mathcal L_2=\E_x\big[1-\tfrac12 p^\top(q_a+q_b)\big].
\end{equation}
Although this objective encourages the encoder to recognize which sounds are present in the mixture, it does not explicitly associate each description with its corresponding acoustic components, a limitation we address through R3.

\paragraph{R3. Auxiliary target extraction.}
We use the caption embedding $q_s$ to specify which source $s\in\{a,b\}$ to recover. We adapt auxiliary generative supervision \citep{same} by training a small flow model to predict the features of $s$ given the mixture and $q_s$. Let $u_s$ and $u_x$ denote the source and mixture encodings scaled by the same per-channel standard deviations. Starting from standard Gaussian noise $\epsilon$, define $u_t=(1-t)\epsilon+t u_s$. The model predicts the velocity toward the requested source,
\begin{equation}
\label{eq:r3}
 \mathcal L_3=\E\big[\|v_\phi(u_t,t,u_x,q_s)-(u_s-\epsilon)\|_2^2\big].
\end{equation}
We compute this loss for both sources in each mixture and give them equal weight. We stop gradients through the clean encoding in both the noisy input and the velocity target. The extraction loss thus trains the encoder through the mixture alone.

\paragraph{Adaptive weighting.}
The objectives have different scales. We balance them by assigning each a target share of the sum of their weighted gradient norms \citep{encodec}. For the set $A$ of auxiliary objectives active on the encoder, we minimize
\begin{equation}
\label{eq:weighted}
 \mathcal L=\mathcal L_{\rm base}+\sum_{i\in A}\lambda_i\mathcal L_i .
\end{equation}
Let $s_i$ denote the target share of objective $i$ and $\bar g_i$ its smoothed, unweighted gradient norm at the encoder's output projection \citep{gradnorm}. With the base coefficient fixed at one, matching the relative norms to the target ratios gives
\begin{equation}
\label{eq:adaptive}
 \lambda_i=\frac{s_i}{s_{\rm base}}\,
            \frac{\bar g_{\rm base}}{\bar g_i}.
\end{equation}
We set $s_i=1/6$ for $i\in A$. The base objective receives the remaining share $s_{\rm base}=1-|A|/6$.

\subsection{Extracting the Requested Sound}
\label{sec:framework}
We discard the auxiliary heads after autoencoder training. We train a fresh downstream separator on each frozen representation, keeping the architecture and text conditioning fixed.

\paragraph{Conditional flow matching.}
Given a mixture $x$ and a target source $s$, we obtain their latent representations $z_x$ and $z_s$ using the frozen encoder, followed by channel-wise normalization with training set statistics. We sample $\epsilon\sim\mathcal N(0,I)$ and construct a linear interpolation $z_t=(1-t)\epsilon+t z_s$. We concatenate $z_x$ and $z_t$ along the channel dimension before projection. For query $q$, we train the separator to predict the velocity using the FM loss~\citep{flowmatching}
\begin{equation}
 \mathcal L_{\mathrm{FM}}=\E\big[\|v_\theta(z_t,t,z_x,q)-(z_s-\epsilon)\|_2^2\big].
\end{equation}
At inference, we integrate the predicted velocity from $t=0$ to $t=1$ starting from Gaussian noise and decode the resulting target representation after denormalization to obtain the extracted waveform.

\paragraph{Language conditioning.}
The separator projects \mbox{T5~\citep{t5}} and CLAP text features independently (Figure~\ref{fig:mmdit}). We form the global conditioning vector $c$ by adding the projected pooled CLAP embedding to the time embedding. Dual-stream blocks give audio and text separate weights while allowing joint attention \citep{mmdit}. Single-stream blocks then process the combined sequence with shared weights, following FLUX \citep{flux}. Appendix~\ref{app:architecture} details both blocks.
\section{Experimental Setup}
\label{sec:experiments}

\paragraph{Data.}
Our training corpus combines AudioSetCaps~\citep{audiosetcaps}, AudioCaps train~\citep{kim-etal-2019-audiocaps}, and Clotho development~\citep{clotho}. After removing duplicates and AudioCaps and AudioSet evaluation videos, we retain 1,736,548 recordings. We crop each captioned recording to at most 10~s and mix pairs online at SNRs sampled uniformly from $-5$ to $10$~dB. We use validation data for representation diagnostics and five test sets for extraction. On AudioCaps, Clotho, ESC-50~\citep{esc50}, and MusicCaps~\citep{musiccaps}, we randomly pair recordings at 0~dB SNR, using each as the target once. For DCASE 2024 Task~9~\citep{dcase2024}, we use the 3,000 official synthetic mixtures and queries.

\paragraph{Training.}
We train eight autoencoders with the same architecture. One uses R0 alone, and the other seven each add a different combination of R1, R2, and R3 to R0. At each of the 200k updates, all variants receive the same batch of 32 mixtures. After 50k updates, we add the feature matching and adversarial losses. We then freeze each autoencoder and train a separate FM separator on its latents for 200k updates with 192 mixtures per batch. We use AdamW with a cosine learning rate schedule in both stages, as is detailed in Appendix~\ref{app:architecture}.

\paragraph{Evaluation.}
We apply the diagnostics in Section~\ref{sec:representation-study} to each frozen representation. For evaluation, we prioritize perceptual quality and semantic alignment because generative methods do not guarantee exact sample-level accuracy~\citep{judge}. SAJ thus estimates human ratings of overall quality (Ovrl), target retention (recall), interference suppression (precision), and target fidelity (faithfulness). We further compare the output to both the isolated target recording (A-A) and the text query (A-T) using CLAP cosine similarity~\citep{clap}. Appendix~\ref{app:sdr} reports SDR and SI-SDR on the four sets with isolated targets. To balance extraction quality and computational cost, we use 10 Euler steps for all our separators. We report results for RAESep (Full) with and without classifier-free guidance (CFG), using a guidance scale of~5 selected on AudioCaps validation (Appendix~\ref{app:sampling}).


\section{Experimental Results}
\label{sec:results}

\subsection{Representation Diagnostics}
\label{sec:ae-diagnostics}

\begin{table}[!t]
\centering\footnotesize
\setlength{\tabcolsep}{1pt}
\begin{tabular*}{\columnwidth}{@{\extracolsep{\fill}}l*{5}{c}@{}}
\toprule
\multirow{3}{*}[-5pt]{Terms} & \multicolumn{5}{c}{Representation Diagnostics}\\
\cmidrule(l){2-6}
 & Recon. & D1 & \multicolumn{2}{c}{D2} & D3\\
\cmidrule(lr){2-2}\cmidrule(lr){3-3}\cmidrule(lr){4-5}\cmidrule(l){6-6}
 & Dist.$\mkern1mu\downarrow$ & mAP$\mkern1mu\uparrow$ & Clean R@10$\mkern1mu\uparrow$ & Mix R@10$\mkern1mu\uparrow$ & Ovrl$\mkern1mu\uparrow$\\
\midrule
\tblshade{AcousticTint}{\linewidth}R0 & 0.3528 & 23.12 & 18.38 & 7.78 & 2.3018\\
\addlinespace[1.5pt]
R1 & \tablebest{0.3007} & 50.14 & 76.77 & 27.27 & 2.6461\\
\addlinespace[1.5pt]
R1+R2 & 0.3029 & 49.76 & \underline{84.44} & \underline{30.61} & \underline{2.7800}\\
R1+R3 & \underline{0.3015} & \tablebest{50.33} & 78.79 & 27.68 & 2.7577\\
\addlinespace[1.5pt]
\tblshade{FullTint}{\linewidth}Full & 0.3155 & \underline{50.18} & \tablebest{85.66} & \tablebest{31.11} & \tablebest{2.8580}\\
\bottomrule
\end{tabular*}
\caption{Diagnostics for the acoustic baseline (R0) and the four variants with distillation (R1).}
\label{tab:rae_diagnostics}
\end{table}

\begin{table*}[!t]
\centering\footnotesize
\setlength{\tabcolsep}{1.5pt}
\renewcommand{\arraystretch}{0.91}
\setlength{\aboverulesep}{1.3pt}
\setlength{\belowrulesep}{1.5pt}
\newcommand{\datasetrow}[2]{%
  \multicolumn{14}{@{}l@{}}{%
    \setlength{\fboxsep}{0pt}%
    \rlap{\colorbox{#1}{\makebox[\textwidth][l]{\strut\hspace{.45em}#2}}}%
  }\\%
}
\begin{tabular*}{\textwidth}{@{\extracolsep{\fill}}l*{13}{c}@{}}
\toprule
\multirow{3}{*}{Metric}
  & \multicolumn{2}{c}{Reference}
  & \multicolumn{6}{c}{Published baselines}
  & AESep
  & \multicolumn{2}{c}{SSLSep}
  & \multicolumn{2}{c@{}}{RAESep}\\
\cmidrule(lr){2-3}\cmidrule(lr){4-9}\cmidrule(lr){10-10}
\cmidrule(lr){11-12}\cmidrule(l){13-14}
  & & & \scriptsize AudioSep & \scriptsize CLAPSep & \scriptsize OmniSep
  & \scriptsize MARS-Sep & \scriptsize FlowSep & \scriptsize SAM Audio
  & & & & & \\
  & \multirow{-2}{*}{Mix.} & \multirow{-2}{*}{GT}
  & \scriptsize\citeyearpar{audiosep} & \scriptsize\citeyearpar{clapsep}
  & \scriptsize\citeyearpar{omnisep} & \scriptsize\citeyearpar{marssep}
  & \scriptsize\citeyearpar{flowsep} & \scriptsize\citeyearpar{samaudio}
  & \multirow{-2}{*}{R0} & \multirow{-2}{*}{\scriptsize BEATs}
  & \multirow{-2}{*}{\scriptsize Dasheng} & \multirow{-2}{*}{Full}
  & \multirow{-2}{*}{\scriptsize\textit{w/ CFG}}\\
\midrule
Output (kHz) & - & - & 32 & 32 & 16 & 16 & 16 & 48 & 32 & 16 & 16 & 32 & 32\\
Params (M) & - & - & 26.4 & 114.5 & 30.3 & 30.3 & 265.5 & 2936.4 & 370.5 & 372.0 & 372.0 & 370.5 & 370.5\\
TFLOPs/10~s & - & - & 0.492 & 0.086 & 0.079 & 0.079 & 2.772 & 41.005 & 0.724 & 2.599 & 1.331 & 0.724 & 1.449\\
\midrule
\datasetrow{FullTint}{\textit{AudioCaps}}
Ovrl   & 1.324 & 3.340 & 3.084 & 3.175 & 2.649 & 2.629 & 2.812 & 2.641 & 3.050 & 3.193 & 3.203 & \underline{3.213} & \tablebest{3.359}\\
Recall & 4.990 & 4.809 & \tablebest{4.848} & \underline{4.782} & 4.589 & 4.596 & 4.706 & 3.688 & 4.628 & 4.685 & 4.697 & 4.721 & 4.762\\
Prec.  & 1.300 & 3.363 & 3.098 & 3.206 & 2.701 & 2.685 & 2.847 & 3.027 & 3.104 & 3.232 & 3.244 & \underline{3.246} & \tablebest{3.395}\\
Faith. & 4.877 & 4.623 & \underline{4.545} & 4.448 & 4.062 & 4.030 & 4.341 & 3.572 & 4.366 & 4.409 & 4.433 & 4.521 & \tablebest{4.562}\\
\addlinespace[.65pt]
A-A    & 0.626 & 1.000 & \underline{0.849} & \tablebest{0.862} & 0.663 & 0.663 & 0.784 & 0.575 & 0.741 & 0.835 & 0.790 & 0.834 & 0.839\\
A-T    & 0.365 & 0.491 & \tablebest{0.439} & \underline{0.429} & 0.335 & 0.333 & 0.408 & 0.218 & 0.365 & 0.427 & 0.388 & 0.416 & 0.428\\
\midrule
\datasetrow{SSLTint}{\textit{DCASE}}
Ovrl   & 1.469 & - & 3.456 & 3.077 & 2.905 & 2.866 & 3.337 & 2.985 & 3.194 & 3.353 & \underline{3.470} & 3.353 & \tablebest{3.667}\\
Recall & 4.972 & - & \underline{4.841} & \tablebest{4.848} & 4.575 & 4.548 & 4.617 & 3.981 & 4.632 & 4.728 & 4.730 & 4.747 & 4.757\\
Prec.  & 1.431 & - & 3.512 & 3.114 & 3.062 & 3.035 & 3.487 & 3.394 & 3.280 & 3.427 & \underline{3.538} & 3.416 & \tablebest{3.763}\\
Faith. & 4.753 & - & \underline{4.439} & 4.384 & 3.951 & 3.913 & 4.277 & 3.781 & 4.270 & 4.397 & 4.408 & 4.433 & \tablebest{4.468}\\
\addlinespace[.65pt]
A-T    & 0.316 & - & \tablebest{0.410} & 0.383 & 0.330 & 0.326 & 0.373 & 0.278 & 0.355 & 0.391 & 0.383 & 0.380 & \underline{0.399}\\
\midrule
\datasetrow{AcousticTint}{\textit{Clotho}}
Ovrl   & 1.557 & 3.782 & 3.380 & \underline{3.425} & 2.948 & 2.937 & 3.220 & 3.087 & 3.124 & 3.381 & 3.337 & 3.376 & \tablebest{3.674}\\
Recall & 4.978 & 4.871 & \tablebest{4.885} & \underline{4.855} & 4.488 & 4.506 & 4.572 & 4.116 & 4.628 & 4.737 & 4.709 & 4.734 & 4.747\\
Prec.  & 1.530 & 3.805 & 3.400 & \underline{3.466} & 3.132 & 3.111 & 3.388 & 3.448 & 3.216 & 3.460 & 3.415 & 3.437 & \tablebest{3.761}\\
Faith. & 4.864 & 4.683 & \tablebest{4.583} & 4.497 & 3.834 & 3.824 & 4.232 & 3.899 & 4.309 & 4.369 & 4.350 & 4.484 & \underline{4.525}\\
\addlinespace[.65pt]
A-A    & 0.654 & 1.000 & \tablebest{0.806} & \underline{0.805} & 0.610 & 0.614 & 0.732 & 0.616 & 0.678 & 0.766 & 0.735 & 0.762 & 0.770\\
A-T    & 0.333 & 0.431 & \underline{0.405} & 0.383 & 0.302 & 0.303 & 0.360 & 0.280 & 0.353 & 0.398 & 0.384 & 0.388 & \tablebest{0.411}\\
\midrule
\datasetrow{SingleTint}{\textit{ESC-50}}
Ovrl   & 1.876 & 4.333 & 3.825 & \tablebest{4.014} & 3.262 & 3.162 & 3.379 & 2.959 & 3.421 & 3.634 & 3.617 & 3.662 & \underline{3.985}\\
Recall & 4.973 & 4.912 & \tablebest{4.913} & \underline{4.874} & 4.641 & 4.595 & 4.661 & 3.240 & 4.488 & 4.710 & 4.481 & 4.643 & 4.690\\
Prec.  & 1.805 & 4.395 & 3.847 & \underline{4.088} & 3.494 & 3.434 & 3.448 & 4.074 & 3.611 & 3.734 & 3.895 & 3.816 & \tablebest{4.165}\\
Faith. & 4.929 & 4.857 & \tablebest{4.773} & \underline{4.711} & 4.140 & 4.072 & 4.403 & 3.216 & 4.323 & 4.573 & 4.318 & 4.522 & 4.625\\
\addlinespace[.65pt]
A-A    & 0.673 & 1.000 & \underline{0.848} & \tablebest{0.852} & 0.669 & 0.657 & 0.739 & 0.538 & 0.644 & 0.769 & 0.723 & 0.753 & 0.784\\
A-T    & 0.275 & 0.418 & \tablebest{0.366} & \underline{0.365} & 0.237 & 0.225 & 0.292 & 0.219 & 0.260 & 0.322 & 0.302 & 0.318 & 0.345\\
\midrule
\datasetrow{PairTint}{\textit{MusicCaps}}
Ovrl   & 1.362 & 3.273 & 2.475 & 2.446 & 2.128 & 2.143 & 2.238 & \underline{3.024} & 2.738 & 3.003 & 2.935 & 2.936 & \tablebest{3.119}\\
Recall & 4.997 & 4.815 & \tablebest{4.826} & \underline{4.800} & 4.680 & 4.470 & 4.702 & 4.182 & 4.666 & 4.693 & 4.707 & 4.706 & 4.716\\
Prec.  & 1.335 & 3.282 & 2.493 & 2.446 & 2.196 & 2.287 & 2.263 & \tablebest{3.211} & 2.756 & 3.030 & 2.967 & 2.958 & \underline{3.151}\\
Faith. & 4.882 & 4.584 & \underline{4.444} & 4.349 & 4.119 & 3.723 & 4.243 & 3.991 & 4.332 & 4.372 & 4.374 & 4.427 & \tablebest{4.453}\\
\addlinespace[.65pt]
A-A    & 0.772 & 1.000 & 0.864 & 0.806 & 0.713 & 0.613 & 0.768 & 0.696 & 0.805 & 0.867 & 0.845 & \underline{0.873} & \tablebest{0.875}\\
A-T    & 0.472 & 0.542 & \tablebest{0.536} & 0.484 & 0.443 & 0.358 & 0.472 & 0.420 & 0.493 & \underline{0.529} & 0.514 & 0.515 & 0.522\\
\bottomrule
\end{tabular*}
\caption{Main test results. Mix. and GT denote the mixture and target. Both cost metrics refer to the separator alone.}
\label{tab:main_results}
\end{table*}

We first test how much of the semantic information in Dasheng transfers to a compact autoencoder through distillation (Table~\ref{tab:rae_diagnostics}). Adding R1 to reconstruction raises event mAP on AudioSet Strong from 23.12 to 50.14, close to the 51.09 achieved by Dasheng at twice the frame rate. The same features also make source descriptions easier to retrieve. Mixture caption recall on AudioCaps rises from 7.78 to 27.27\%, even though R1 uses no text during autoencoder training.

Event mAP varies by less than one point across the four distilled variants, but their usefulness for extraction still differs. Adding caption alignment (R2) to R1 improves mixture caption recall more than auxiliary extraction (R3) does. Both yield similar gains for the small diagnostic separator. With all three objectives, Full achieves the highest caption recall and the best diagnostic extraction score.

\subsection{Extraction Quality and Efficiency}
\label{sec:discussion}

We next examine whether the gains on the diagnostic tasks translate into better extraction and how the choice of representation affects separator cost.

\subsubsection{Comparison of Audio Representations}

\paragraph{Comparison with the acoustic-only baseline.}
AESep uses the acoustic autoencoder (R0), SSLSep uses frozen BEATs or Dasheng features, and RAESep uses the full C-RAE. With the same separator backbone and no guidance, both SSLSep variants and RAESep outperform AESep in overall SAJ and CLAP similarity across the five test sets (Table~\ref{tab:main_results}). AESep and RAESep share the same autoencoder architecture and incur identical separator costs, isolating the effect of autoencoder supervision.

\begin{figure*}[!t]
\centering
\includegraphics[width=\textwidth]{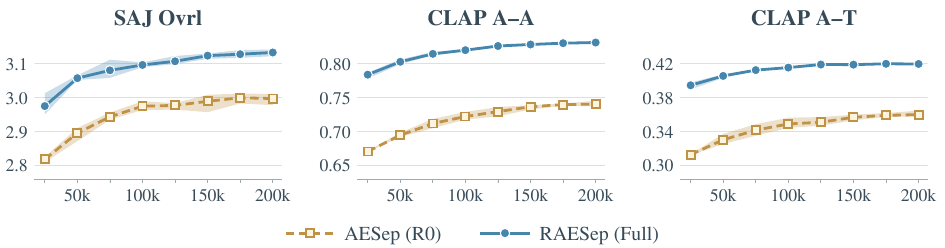}
\caption{AudioCaps validation over three runs. Lines show means and shaded bands span the observed ranges.}
\label{fig:fm-training}
\end{figure*}

The choice of representation also affects how quickly the separator learns. Figure~\ref{fig:fm-training} shows AudioCaps validation scores for RAESep and AESep every 25k separator updates. By 50k updates, RAESep's mean scores exceed those of AESep at 200k updates on all three metrics. The gap persists across the remaining checkpoints. These results suggest that shaping the latent representation through auxiliary supervision makes it easier for the separator to infer target features from the mixture and text query, improving both learning efficiency and final extraction quality without increasing inference cost.

\begin{table*}[!t]
\centering\footnotesize
\begin{tabular*}{\textwidth}{@{\extracolsep{0pt plus 1fil minus 1fil}}l!{\hspace{3pt}}*{3}{c}!{\hspace{3pt}}*{2}{c}!{\hspace{3pt}}*{3}{c}!{\hspace{3pt}}*{3}{c}!{\hspace{3pt}}*{3}{c}@{}}
\toprule
 & \multicolumn{3}{c}{AudioCaps} & \multicolumn{2}{c}{DCASE} & \multicolumn{3}{c}{Clotho} & \multicolumn{3}{c}{ESC-50} & \multicolumn{3}{c}{MusicCaps}\\
\cmidrule(lr){2-4}\cmidrule(lr){5-6}\cmidrule(lr){7-9}\cmidrule(lr){10-12}\cmidrule(l){13-15}
Terms & Ovrl & A-A & A-T & Ovrl & A-T & Ovrl & A-A & A-T & Ovrl & A-A & A-T & Ovrl & A-A & A-T\\
\midrule
\tblshade{AcousticTint}{\linewidth}R0 & 3.0501 & 0.7409 & 0.3653 & 3.1943 & 0.3554 & 3.1243 & 0.6775 & 0.3533 & 3.4206 & 0.6440 & 0.2595 & 2.7380 & 0.8055 & 0.4932\\
R1 & 3.1894 & 0.8133 & 0.4033 & 3.2837 & 0.3738 & 3.3277 & 0.7474 & 0.3815 & 3.6578 & 0.7354 & 0.3084 & 2.8962 & 0.8596 & 0.5102\\
\addlinespace[1.5pt]
R1+R2 & 3.2064 & 0.8197 & 0.4070 & 3.2940 & 0.3762 & 3.3751 & 0.7545 & 0.3844 & \tablebest{3.6632} & \tablebest{0.7551} & \tablebest{0.3183} & 2.9198 & 0.8631 & 0.5077\\
R1+R3 & \tablebest{3.2296} & \underline{0.8310} & \underline{0.4144} & \underline{3.3225} & \underline{0.3781} & \tablebest{3.4145} & \tablebest{0.7639} & \tablebest{0.3893} & 3.6113 & 0.7335 & 0.3062 & \underline{2.9330} & \underline{0.8721} & \underline{0.5143}\\
\tblshade{FullTint}{\linewidth}Full & \underline{3.2134} & \tablebest{0.8339} & \tablebest{0.4157} & \tablebest{3.3532} & \tablebest{0.3797} & \underline{3.3763} & \underline{0.7617} & \underline{0.3879} & \underline{3.6622} & \underline{0.7535} & \underline{0.3176} & \tablebest{2.9355} & \tablebest{0.8725} & \tablebest{0.5155}\\
\bottomrule
\end{tabular*}
\caption{Overall SAJ and CLAP scores ($\uparrow$) without guidance. DCASE lacks isolated targets for A-A.}
\label{tab:ablations}
\end{table*}

\paragraph{Comparison with SSL features.}
SSLSep predicts pretrained audio features directly, whereas RAESep uses them to supervise the C-RAE. This allows us to choose the audio sampling rate and latent frame rate independently of the teacher. Compared with SSLSep (Dasheng), RAESep doubles the sampling rate from 16 to 32~kHz while halving the latent frame rate from 25 to 12.5~Hz. Without guidance, RAESep reduces separator FLOPs by 45.6\% and achieves higher overall SAJ scores on four of the five test sets. Even with CFG, RAESep requires only 1.449~TFLOPs per 10 seconds of audio, compared with 2.599 for SSLSep (BEATs), while achieving higher overall SAJ scores on all five test sets.

\subsubsection{Comparison with Published Systems}

\paragraph{Discriminative methods.}
Without CFG, RAESep achieves higher precision and overall SAJ scores than OmniSep and MARS-Sep on all five test sets (Table~\ref{tab:main_results}). While masking-based methods such as AudioSep~\citep{audiosep} and CLAPSep~\citep{clapsep} exhibit strong recall and faithfulness, both metrics remain high even for the unprocessed mixture, where all interfering sounds are retained. This observation highlights the importance of interference suppression in assessing extraction quality. With CFG, RAESep surpasses AudioSep and CLAPSep in precision on all five sets and in overall SAJ on four.

\paragraph{Generative methods.}
Among generative methods, RAESep exhibits strong semantic alignment and perceptual quality. Even without CFG, RAESep consistently outperforms FlowSep and SAM Audio in CLAP A-T across all five test sets. Applying CFG further improves interference suppression and yields higher overall SAJ scores than both methods on every test set.

\subsection{Ablation of Auxiliary Objectives}
\label{sec:representation-ablations}

We first compare R1 with the acoustic baseline (R0), then add R2 and R3 to R1 separately and together (Table~\ref{tab:ablations}). Appendix Table~\ref{tab:all_ablations} reports the full set of eight combinations.

\paragraph{Audio feature distillation.}
The gains from distillation in the representation diagnostics carry over to downstream extraction. Relative to R0, R1 improves overall SAJ scores and query similarity on all five test sets, as well as target similarity on all four sets with isolated references. The largest gains occur on ESC-50, where queries are sound event labels, consistent with the substantial improvement in event recognition reported in Table~\ref{tab:rae_diagnostics}.

\paragraph{Language supervision.}
With distillation enabled, caption alignment (R2) improves target similarity on all four test sets with isolated references, and auxiliary target extraction (R3) does so on three. Combining both objectives (Full) improves overall SAJ scores over R1 on all five test sets and yields the highest query similarity on three. These gains arise despite nearly identical event recognition scores and slightly higher reconstruction errors, suggesting that language supervision provides additional cues for extraction beyond those captured by event recognition and reconstruction fidelity.

\section{Conclusion}
Reconstruction fidelity is a poor predictor of performance when selecting representations for target sound extraction. Through distillation, C-RAE retains much of a pretrained audio encoder's ability to recognize sound events while encoding 32~kHz audio at 12.5~Hz. Supervision from source descriptions further improves extraction. Paired with a flow-matching separator, RAESep consistently outperforms its purely acoustic counterpart and achieves competitive results across five test sets. These findings highlight the importance of shaping latent representations for target sound extraction.
\label{endofmain}

\section*{Limitations}
Our ablations quantify the effect of each training objective under a common weighting rule. However, each objective can influence multiple properties of the representation simultaneously, making it difficult to isolate their individual contributions to extraction. Moreover, our evaluation relies primarily on mixtures constructed from independently recorded sources. Such mixtures may not fully capture the acoustic complexity of real-world recordings, where sources often share the same reverberant environment. We also do not explicitly evaluate cases in which the queried sound is absent from the mixture. We crop training recordings to at most 10~s and have not evaluated extraction over longer time spans. Finally, we evaluate RAESep at a fixed model scale and training budget, leaving its scalability to larger architectures and training corpora underexplored.

\section*{Ethical Considerations}
Language-queried target sound extraction can improve audio accessibility and facilitate the analysis of complex acoustic scenes. However, the ability to selectively isolate sounds also raises privacy concerns. For example, isolating speech from a noisy recording can make private conversations intelligible without the speakers' knowledge. We recommend obtaining speakers' consent before processing or sharing such recordings. Generative extraction may also introduce plausible details absent from the input or alter subtle acoustic characteristics of the target sound. These discrepancies may be difficult for listeners to detect, particularly when the original recording contains substantial interference. We therefore recommend clearly identifying extracted audio as model-generated and avoiding its use as the sole evidence of what was said or which sounds occurred.

\bibliography{references}
\clearpage
\appendix
\section{Model and Training Details}
\label{app:architecture}

\subsection{Baseline Representations}

\paragraph{Feature extraction.}
All baselines in Table~\ref{tab:ssl_comparison} operate at 16~kHz, the native sampling rate of the SSL encoders. For diagnostics and separation, we crop each recording independently to at most 10~s and pad it on the right with zeros to 10.24~s. Each representation has 768 channels. For MagSpec, we reflect-pad both ends by 608 samples and use a 1,536-point short-time Fourier transform with a Hann window and a 320-sample hop. We retain linear magnitudes below Nyquist for all 512 frames. SSL features come from the last encoder layer. Dasheng-Base\footnote{\url{https://huggingface.co/mispeech/dasheng-base}} yields 256 frames. AudioMAE ViT-B\footnote{\url{https://github.com/facebookresearch/AudioMAE}} and BEATs iter3\footnote{\url{https://github.com/microsoft/unilm/tree/master/beats}} each yield 64 time steps with eight frequency patches per step. We remove the AudioMAE class token and flatten both grids in time-major order.

\paragraph{Waveform decoders.}
Each decoder has six transformer blocks of width 768 with 12 heads and a feed-forward dimension of 2,048. The MagSpec, AudioMAE, and BEATs decoders each have 44.7M parameters and use $2\times$ upsampling after block 3. The Dasheng decoder has 45.9M parameters and uses $2\times$ upsampling after block 1 and again after block 3. Each upsampling layer uses a linear projection to map one token to two consecutive tokens. All four decoders output 100 frames per second. We recover the waveform with a 512-point inverse STFT and a 160-sample hop.

\paragraph{Training.}
We train each decoder for 200k steps on unmixed audio with its feature extractor frozen. Each batch contains 46 clips of 10.24~s. For the first 50k steps, we minimize the log-Mel loss alone. We add feature matching and adversarial losses for the remaining 150k steps. We use one AdamW optimizer for the decoder and another for the MPD and MRD. Both use $\beta_1=0.9$, $\beta_2=0.95$, $\epsilon=10^{-6}$, and weight decay 0.01. Both learning rates decay from $10^{-4}$ to zero on cosine schedules.

\subsection{RAESep}

\paragraph{Autoencoder.}
The encoder takes 10.24~s clips at 32~kHz and computes a complex STFT with a 640-sample Hann window and a 320-sample hop. We concatenate the real and imaginary parts of each frame and project the resulting 642 values to 1,024 dimensions. After blocks~2,~4,~and~6, a linear projection merges adjacent token pairs for $2\times$ downsampling. A final projection yields 128 tokens of dimension 256. The decoder upsamples $2\times$ at the same blocks and predicts 321 log magnitudes and 321 phases for the inverse STFT. Both use eight transformer blocks of width 1,024 with 16 heads and a feed-forward dimension of 3,072.

\paragraph{Auxiliary heads.}
R1 and R2 use $256\times1{,}536$ and $256\times512$ linear layers, respectively. R3 uses four transformer blocks of width 768 with 12 heads and a feed-forward dimension of 2,304. As shown in Table~\ref{tab:training_cost}, the auxiliary heads, MPD and MRD add 79.1M parameters during training only.

\begin{figure*}[t]
 \centering
 \includegraphics[width=\textwidth]{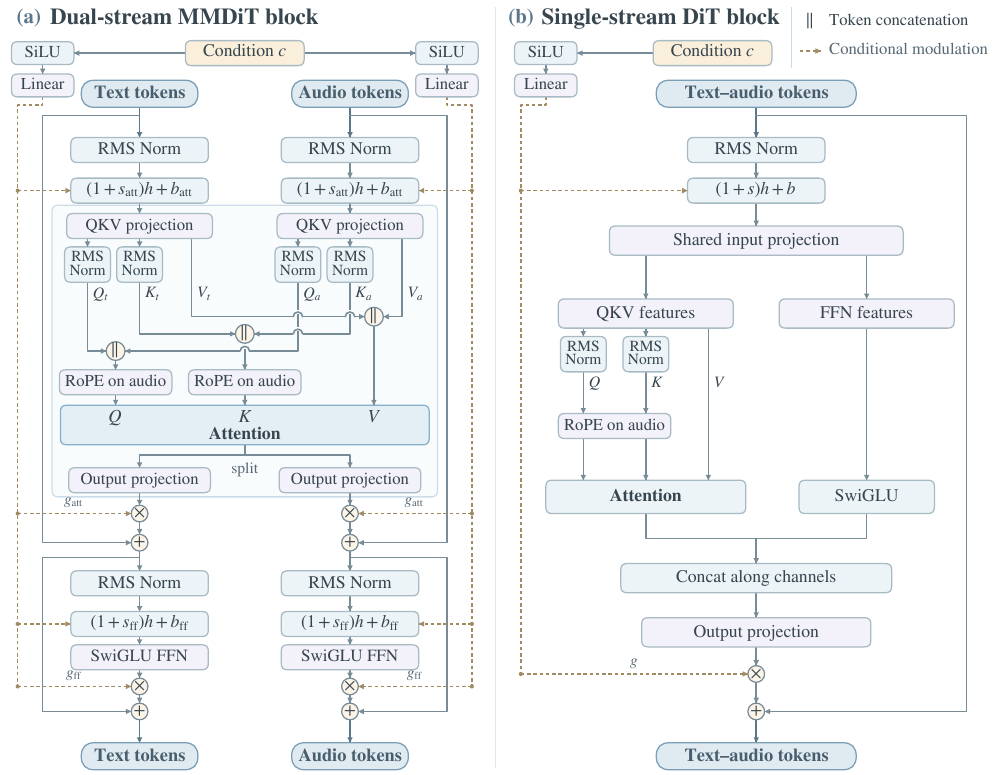}
 \caption{Separate (a) and shared (b) residual paths. Dashed arrows show how $c$ modulates both blocks.}
 \label{fig:mmdit_blocks}
\end{figure*}

\paragraph{Separator.}
RAESep, AESep, and SSLSep use the same FM backbone. All blocks have width 1,024, 16 heads, and a feed-forward dimension of 3,072. Four dual-stream blocks in Figure~\ref{fig:mmdit_blocks}(a) use joint attention and separate projections and MLPs~\citep{mmdit}. Twelve single-stream blocks in Figure~\ref{fig:mmdit_blocks}(b) concatenate parallel attention and SwiGLU outputs for a gated residual projection~\citep{flux}. Both use projected CLAP\footnote{\url{https://huggingface.co/laion/larger_clap_general}} and T5\footnote{\url{https://huggingface.co/google-t5/t5-base}} tokens and rotary embeddings on audio queries and keys. $c$ modulates DiT blocks with adaLN-zero~\citep{peebles2023scalable}.

\begin{table}[!t]
\centering\footnotesize
\begin{tabular*}{\columnwidth}{@{\extracolsep{\fill}}clrr@{}}
\toprule
Stage & Component & Params. & GPU-hours \\
\midrule
\multirow{3}{*}{1} & Encoder and decoder & 232.7M & \multirow{3}{*}{73} \\
 & Auxiliary heads & 36.6M & \\
 & MPD and MRD & 42.5M & \\
\midrule
2 & FM separator & 370.5M & 46 \\
\bottomrule
\end{tabular*}
\caption{Training Full takes about 119 GPU-hours on one 80~GB NVIDIA H100. Parameter counts exclude frozen text encoders.}
\label{tab:training_cost}
\end{table}

\paragraph{Training.}
We train the autoencoder with AdamW using $\beta_1=0.9$, $\beta_2=0.95$, $\epsilon=10^{-6}$, weight decay 0.01, and cosine learning rate decay from $10^{-4}$ to zero. R3 divides clean and mixture features by the same channel standard deviations without centering. We estimate these from exponential moving averages (EMAs) of the first two moments of clean features with decay 0.999. For the first 5k steps, R3 updates only its flow head. It then enters the active set $A$ and updates the mixture encoder. We update the coefficients every 50 steps using an EMA of gradient norms at the encoder output projection with decay 0.99.

We then freeze the C-RAE and train the separator with the same AdamW settings and cosine schedule. We normalize the mixture and target latents per channel using training set statistics. For CFG, we drop T5 and CLAP independently with probability 0.2 each. We draw $t_n=\operatorname{sigmoid}(\xi)$ with $\xi\sim\mathcal N(0,1)$ and apply the time shift of \citet{representation_rae},
\begin{equation}
 \label{eq:time_shift}
 t=f(t_n)=\frac{\rho t_n}{1+(\rho-1)t_n},\qquad \rho=\sqrt{n/m}.
\end{equation}
For RAESep, $n=4096$ and $m=128\times256$ give $\rho<1$, favoring noisier inputs.

\paragraph{Compute.}
Training all 12 systems took about 1,868 GPU-hours. The eight autoencoders and their separators used 954 H100 GPU-hours, of which Full accounted for 119 as shown in Table~\ref{tab:training_cost}. The four baseline decoders used 177 H100 GPU-hours and their separators 737 RTX~5090 GPU-hours.

\section{Evaluation Protocol}
\label{app:evaluation}

\subsection{Representation Diagnostics}
\label{app:diagnostic-splits}

\paragraph{Reconstruction.}
We reconstruct 495 clean AudioCaps validation clips at native rates, trim to the original duration, and compare at 16~kHz. We compute 128 Mel bands from STFT magnitudes with a 1,024-point FFT and a 256-sample hop. We floor values at $10^{-5}$, take natural logs, and average absolute differences over time, bands, and clips.

\paragraph{Probe training.}
We train each of the three probes on frozen features for 5k steps with 64 recordings per batch. The learning rate is $10^{-3}$ for D1 and D2 and $10^{-4}$ for D3.

\paragraph{Event recognition (D1).}
We label 160~ms windows with AudioSet Strong. We average two C-RAE tokens, four Dasheng frames, or eight MagSpec frames per window. For AudioMAE and BEATs, we average eight frequency patches at one time step. We train an affine map on 5,946,635 windows and validate on 816,029 from the evaluation split, reporting mAP over 351 classes.

\paragraph{Caption retrieval (D2).}
We fit an affine map from time-averaged, unstandardized features to CLAP text embeddings using a symmetric contrastive loss and one caption per clean AudioCaps clip. The 495 validation clips yield 2,309 unique captions from 2,475 annotations. We rank captions by cosine similarity for each clean clip and each of 495 mixtures. R@10 measures the fraction of sources with a caption in the top ten.

\paragraph{Diagnostic separation (D3).}
We train a four-layer conditional FM transformer of width 768 on AudioCaps independently of R3 and the downstream separator. Each batch contains 32 mixtures with two caption-source pairs each. We report overall SAJ on 495 validation mixtures at 0~dB using ten unguided Euler steps.

\paragraph{Downstream validation.}
For each baseline representation, we train a separator with the same architecture and training protocol as RAESep. We use ten unguided Euler steps on 495 AudioCaps validation mixtures at 0~dB and 3,000 DCASE validation pairs with official captions and gains. For Figure~\ref{fig:fm-training}, we evaluate AESep and RAESep on the same AudioCaps validation mixtures every 25k updates. We train each separator for three independent runs with different randomization. We keep the global batch size at 192 mixtures across all three runs.

\subsection{Test Protocol}
\label{app:test-data}

\paragraph{Mixtures and queries.}
Table~\ref{tab:test_sets} lists the test inputs. DCASE provides the mixtures and queries for its synthetic evaluation split. For the other four datasets, we randomly permute the recordings and pair each with its cyclic successor. For Clotho, we use the central 10~s, so captions may describe events outside the crop. Before pairing ESC-50 clips, we exclude 94 that share a Freesound ID with a Clotho training recording and zero-pad the rest from 5 to 10~s.

\begin{table}[!t]
\centering\footnotesize
\begin{tabular*}{\columnwidth}{@{\extracolsep{\fill}}lrl@{}}
\toprule
Dataset & Mixtures & Query \\
\midrule
AudioCaps & 963 & First caption \\
DCASE Task~9 & 3,000 & Official query \\
Clotho & 1,045 & First caption \\
ESC-50 & 1,906 & Category name \\
MusicCaps & 995 & Original description \\
\bottomrule
\end{tabular*}
\caption{Test mixtures and queries. We use 963 of 975 AudioCaps clips and 995 of 1,000 balanced MusicCaps clips due to data availability.}
\label{tab:test_sets}
\end{table}

\paragraph{Published systems.}
We use the officially released checkpoints and recommended inference settings for all baselines\footnote{%
  Hugging Face hosts the checkpoints for
  \href{https://huggingface.co/spaces/Audio-AGI/AudioSep/blob/main/checkpoint/audiosep_base_4M_steps.ckpt}{AudioSep},
  \href{https://huggingface.co/spaces/AisakaMikoto/CLAPSep/blob/main/model/best_model.ckpt}{CLAPSep},
  \href{https://huggingface.co/Exgc/OmniSep/blob/main/best_model.pt}{OmniSep},
  \href{https://huggingface.co/zihan-audio/MARS-sep/blob/main/best_model.pt}{MARS-Sep}, and
  \href{https://huggingface.co/facebook/sam-audio-large}{SAM Audio Large}.
  The official \href{https://zenodo.org/records/13869712}{FlowSep} checkpoint is available on Zenodo.}.
We run FlowSep for 20 Euler steps and SAM Audio Large for 16 steps with a midpoint solver. For a fair comparison, we provide CLAPSep with only a positive query and generate a single candidate with SAM Audio Large, disabling both span prediction and candidate reranking.

\paragraph{RAESep inference.}
We evaluate the separator after 200k updates using EMA weights with decay 0.9995. We fix the initial noise across the eight ablations and both sampling modes of Full. For $K$ Euler steps, we apply the shift in Eq.~\ref{eq:time_shift} to a uniform grid, setting $\tau_k=f(k/K)$ for $k=0,\ldots,K$. This gives smaller steps near the initial noise and larger steps near the target.

At each step, $v_q$ uses both text streams and $v_{\varnothing}$ uses neither. For a fixed mixture, noisy target, and time, classifier-free guidance~\citep{cfg} combines the two velocities as
\begin{equation}
 v_w = v_{\varnothing}+w(v_q-v_{\varnothing}).
\end{equation}
The Euler update adds $(\tau_{k+1}-\tau_k)v_w$ to the latent. For unguided sampling, we evaluate only $v_q$.

\paragraph{Scoring.}
We use the official SAM audio judge checkpoint\footnote{\url{https://huggingface.co/facebook/sam-audio-judge}} for perceptual scores. For A-A and A-T, we use the CLAP checkpoint \texttt{630k-best.pt}\footnote{\url{https://huggingface.co/lukewys/laion_clap/blob/main/630k-best.pt}}, which differs from the one used for training. The DCASE evaluation split lacks isolated references, so we report A-T but not A-A. For evaluations with external models, we follow the official evaluation protocols for both metrics. We average scores over queries within each dataset, with one output per query. For our systems, these averages come from one training run per configuration.

\begin{table*}[!t]
\ifdefined\XeTeXversion\fi
\centering\footnotesize
\setlength{\tabcolsep}{3pt}
\renewcommand{\arraystretch}{0.91}
\setlength{\aboverulesep}{1.3pt}
\setlength{\belowrulesep}{1.5pt}
\begin{tabular*}{\textwidth}{@{\extracolsep{\fill}}ll*{4}{c}!{\hspace{6pt}}*{4}{c}@{}}
\toprule
\multirow{2}{*}{Evaluation} & \multirow{2}{*}{Metric}
  & \multicolumn{4}{c}{Without distillation}
  & \multicolumn{4}{c@{}}{With distillation}\\
\cmidrule(lr){3-6}\cmidrule(l){7-10}
 & & R0 & R2 & R3 & R2+R3 & R1 & R1+R2 & R1+R3 & Full\\
\midrule
\multirow{5}{*}{\textit{Diagnostics}} & Dist.$\downarrow$ & 0.3528 & \underline{0.2881} & 0.3454 & \tablebest{0.2653} & 0.3007 & 0.3029 & 0.3015 & 0.3155\\
& D1 mAP & 23.12 & 32.66 & 27.03 & 31.49 & 50.14 & 49.76 & \tablebest{50.33} & \underline{50.18}\\
& D2 Clean R@10 & 18.38 & 63.23 & 23.64 & 65.66 & 76.77 & \underline{84.44} & 78.79 & \tablebest{85.66}\\
& D2 Mix R@10 & 7.78 & 22.53 & 11.41 & 21.92 & 27.27 & \underline{30.61} & 27.68 & \tablebest{31.11}\\
& D3 Ovrl & 2.3018 & 2.5263 & 2.3683 & 2.5469 & 2.6461 & \underline{2.7800} & 2.7577 & \tablebest{2.8580}\\
\midrule
\multirow{6}{*}{\textit{AudioCaps}} & Ovrl & 3.0501 & 3.0907 & 3.0574 & 3.1258 & 3.1894 & 3.2064 & \tablebest{3.2296} & \underline{3.2134}\\
& Recall & 4.6284 & 4.6798 & 4.6746 & 4.6722 & 4.7052 & 4.7175 & \tablebest{4.7353} & \underline{4.7205}\\
& Precision & 3.1041 & 3.1323 & 3.1126 & 3.1756 & 3.2265 & \underline{3.2471} & \tablebest{3.2712} & 3.2461\\
& Faithfulness & 4.3656 & 4.4162 & 4.3986 & 4.4338 & 4.4924 & 4.5202 & \tablebest{4.5210} & \underline{4.5209}\\
\addlinespace[.65pt]
& A-A & 0.7409 & 0.7589 & 0.7454 & 0.7853 & 0.8133 & 0.8197 & \underline{0.8310} & \tablebest{0.8339}\\
& A-T & 0.3653 & 0.3747 & 0.3671 & 0.3888 & 0.4033 & 0.4070 & \underline{0.4144} & \tablebest{0.4157}\\
\midrule
\multirow{5}{*}{\textit{DCASE}} & Ovrl & 3.1943 & 3.2756 & 3.2120 & 3.3183 & 3.2837 & 3.2940 & \underline{3.3225} & \tablebest{3.3532}\\
& Recall & 4.6320 & 4.6573 & 4.5903 & 4.6459 & 4.7191 & 4.7225 & \underline{4.7321} & \tablebest{4.7468}\\
& Precision & 3.2800 & 3.3590 & 3.3045 & \underline{3.4063} & 3.3464 & 3.3581 & 3.3851 & \tablebest{3.4161}\\
& Faithfulness & 4.2695 & 4.3161 & 4.2521 & 4.3270 & 4.4058 & 4.4262 & \underline{4.4279} & \tablebest{4.4326}\\
\addlinespace[.65pt]
& A-T & 0.3554 & 0.3601 & 0.3539 & 0.3681 & 0.3738 & 0.3762 & \underline{0.3781} & \tablebest{0.3797}\\
\midrule
\multirow{6}{*}{\textit{Clotho}} & Ovrl & 3.1243 & 3.2379 & 3.1690 & 3.2813 & 3.3277 & 3.3751 & \tablebest{3.4145} & \underline{3.3763}\\
& Recall & 4.6277 & 4.6690 & 4.6456 & 4.6880 & 4.7304 & 4.7312 & \tablebest{4.7547} & \underline{4.7343}\\
& Precision & 3.2156 & 3.3157 & 3.2557 & 3.3406 & 3.3888 & \underline{3.4410} & \tablebest{3.4762} & 3.4373\\
& Faithfulness & 4.3088 & 4.3864 & 4.3400 & 4.4255 & 4.4680 & 4.4605 & \tablebest{4.5069} & \underline{4.4844}\\
\addlinespace[.65pt]
& A-A & 0.6775 & 0.7030 & 0.6888 & 0.7282 & 0.7474 & 0.7545 & \tablebest{0.7639} & \underline{0.7617}\\
& A-T & 0.3533 & 0.3653 & 0.3613 & 0.3791 & 0.3815 & 0.3844 & \tablebest{0.3893} & \underline{0.3879}\\
\midrule
\multirow{6}{*}{\textit{ESC-50}} & Ovrl & 3.4206 & 3.4745 & 3.2491 & 3.4348 & 3.6578 & \tablebest{3.6632} & 3.6113 & \underline{3.6622}\\
& Recall & 4.4878 & 4.5357 & 4.4560 & 4.4456 & 4.5514 & \tablebest{4.6685} & 4.5824 & \underline{4.6430}\\
& Precision & 3.6111 & 3.6370 & 3.4449 & 3.6828 & \tablebest{3.8616} & 3.7829 & 3.7950 & \underline{3.8164}\\
& Faithfulness & 4.3225 & 4.3478 & 4.2258 & 4.3031 & 4.4360 & \tablebest{4.5462} & 4.4509 & \underline{4.5224}\\
\addlinespace[.65pt]
& A-A & 0.6440 & 0.6868 & 0.6430 & 0.6857 & 0.7354 & \tablebest{0.7551} & 0.7335 & \underline{0.7535}\\
& A-T & 0.2595 & 0.2796 & 0.2472 & 0.2825 & 0.3084 & \tablebest{0.3183} & 0.3062 & \underline{0.3176}\\
\midrule
\multirow{6}{*}{\textit{MusicCaps}} & Ovrl & 2.7380 & 2.8529 & 2.7469 & 2.8522 & 2.8962 & 2.9198 & \underline{2.9330} & \tablebest{2.9355}\\
& Recall & 4.6663 & 4.6871 & 4.6726 & 4.7055 & \tablebest{4.7255} & 4.6871 & \underline{4.7146} & 4.7059\\
& Precision & 2.7557 & 2.8770 & 2.7708 & 2.8741 & 2.9145 & 2.9401 & \underline{2.9546} & \tablebest{2.9577}\\
& Faithfulness & 4.3319 & 4.3607 & 4.3722 & 4.3947 & \tablebest{4.4421} & 4.4176 & \underline{4.4383} & 4.4266\\
\addlinespace[.65pt]
& A-A & 0.8055 & 0.8433 & 0.8105 & 0.8412 & 0.8596 & 0.8631 & \underline{0.8721} & \tablebest{0.8725}\\
& A-T & 0.4932 & 0.5094 & 0.4965 & 0.5086 & 0.5102 & 0.5077 & \underline{0.5143} & \tablebest{0.5155}\\
\bottomrule
\end{tabular*}
\caption{Diagnostics and test results for all eight ablation variants, grouped by the use of distillation (R1).}
\label{tab:all_ablations}
\ifdefined\XeTeXversion\fi
\end{table*}

\paragraph{Inference cost.}
For Table~\ref{tab:main_results}, we profile all separators on the same 10~s AudioCaps clip with a fixed query and batch size one. We count two FLOPs per multiply-add in convolutions and matrix products (including attention) across all passes, excluding standalone encoders, waveform decoders, and scoring models. Masking systems require one pass, FlowSep 20, and SAM Audio 32. Our ten Euler steps require 10 passes without CFG and 20 with CFG, which evaluates both $v_q$ and $v_{\varnothing}$ per step.

\section{Data and Model Usage}
We use public datasets and pretrained models for noncommercial academic research. The datasets cover speech, music, and environmental sounds, with English captions and queries ranging from event labels to detailed natural language descriptions. We construct synthetic mixtures by linearly combining real recordings, retaining the isolated target signals as ground truth without additional human annotation. Our demonstration uses only CC0-licensed recordings and original text queries. We do not redistribute third-party model weights.

\section{Supplementary Results}
\label{app:results}

\subsection{Auxiliary Objectives}
\label{app:auxiliary}

Table~\ref{tab:all_ablations} further examines the contributions of R2 and R3 without distillation. Both objectives individually improve event recognition, caption retrieval, and diagnostic separation over R0, with R2 yielding particularly large gains in caption retrieval. These gains extend to downstream extraction, where R2 improves query similarity across all test sets. Adding R3 to R2 further improves diagnostic separation and overall SAJ on AudioCaps, DCASE, and Clotho. Interestingly, R2+R3 achieves the lowest reconstruction error among all variants. Adding R1 to obtain Full increases this error but consistently improves both query similarity and overall SAJ across all test sets.

\begin{table}[!t]
\centering\footnotesize
\begin{tabular*}{\columnwidth}{@{\extracolsep{\fill}}lccc@{}}
\toprule
\multirow{2}{*}{Text features} & SAJ & \multicolumn{2}{c}{CLAP}\\
\cmidrule(lr){2-2}\cmidrule(l){3-4}
 & Ovrl$\mkern1mu\uparrow$ & A-A$\mkern1mu\uparrow$ & A-T$\mkern1mu\uparrow$\\
\midrule
T5 only & \underline{3.0970} & 0.8008 & 0.4007\\
CLAP only & 3.0915 & \underline{0.8183} & \underline{0.4150}\\
\addlinespace[1.5pt]
\tblshade{FullTint}{\linewidth}T5 and CLAP & \tablebest{3.0982} & \tablebest{0.8307} & \tablebest{0.4225}\\
\bottomrule
\end{tabular*}
\caption{Text feature ablation at inference.}
\label{tab:conditions}
\end{table}

\begin{table*}[!t]
\centering\footnotesize
\begin{tabular*}{\textwidth}{@{\extracolsep{0pt plus 1fil minus 1fil}}*{12}{c}@{}}
\toprule
\multirow{2}{*}{Steps} & \multirow{2}{*}{NFE} & \multicolumn{10}{c}{Guidance scale}\\
\cmidrule(l){3-12}
 &  & 1 & 1.5 & 2 & 3 & 5 & 7 & 10 & 15 & 20 & 30\\
\midrule
\multicolumn{12}{@{}l@{}}{\tblshade{FullTint}{\linewidth}\hspace{.4em}SAJ-Ovrl $\uparrow$}\\
\addlinespace[2pt]
1 & 1 / 2 & 3.2087 & 3.2216 & 3.1887 & 3.0827 & 2.9437 & 2.8317 & 2.7621 & 2.7042 & 2.6675 & 2.6521\\
5 & 5 / 10 & 3.1172 & 3.1745 & 3.1873 & 3.2264 & 3.2683 & 3.2960 & \tablebest{3.3017} & 3.2934 & 3.2791 & 3.2137\\
10 & 10 / 20 & 3.0982 & 3.1506 & 3.1679 & 3.1890 & 3.2425 & 3.2650 & 3.2811 & \underline{3.3003} & 3.2837 & 3.2341\\
20 & 20 / 40 & 3.0912 & 3.1280 & 3.1421 & 3.1664 & 3.1977 & 3.2154 & 3.2444 & 3.2661 & 3.2558 & 3.1877\\
30 & 30 / 60 & 3.0897 & 3.1262 & 3.1362 & 3.1561 & 3.1846 & 3.2057 & 3.2224 & 3.2461 & 3.2394 & 3.1806\\
\midrule
\multicolumn{12}{@{}l@{}}{\tblshade{SSLTint}{\linewidth}\hspace{.4em}CLAP A-A $\uparrow$}\\
\addlinespace[2pt]
1 & 1 / 2 & 0.7823 & 0.7706 & 0.7477 & 0.7003 & 0.6159 & 0.5556 & 0.4966 & 0.4370 & 0.4013 & 0.3687\\
5 & 5 / 10 & 0.8205 & 0.8235 & 0.8209 & 0.8135 & 0.7982 & 0.7883 & 0.7784 & 0.7678 & 0.7630 & 0.7422\\
10 & 10 / 20 & 0.8307 & 0.8385 & 0.8396 & 0.8374 & 0.8330 & 0.8232 & 0.8126 & 0.8056 & 0.7987 & 0.7667\\
20 & 20 / 40 & 0.8336 & 0.8422 & 0.8460 & 0.8478 & 0.8466 & 0.8422 & 0.8338 & 0.8235 & 0.8155 & 0.7853\\
30 & 30 / 60 & 0.8346 & 0.8433 & 0.8474 & \underline{0.8499} & \tablebest{0.8508} & 0.8463 & 0.8375 & 0.8294 & 0.8203 & 0.7906\\
\midrule
\multicolumn{12}{@{}l@{}}{\tblshade{PairTint}{\linewidth}\hspace{.4em}CLAP A-T $\uparrow$}\\
\addlinespace[2pt]
1 & 1 / 2 & 0.3828 & 0.3808 & 0.3703 & 0.3431 & 0.2914 & 0.2494 & 0.2084 & 0.1630 & 0.1356 & 0.1097\\
5 & 5 / 10 & 0.4151 & 0.4193 & 0.4193 & 0.4149 & 0.4074 & 0.4019 & 0.3971 & 0.3881 & 0.3892 & 0.3758\\
10 & 10 / 20 & 0.4225 & 0.4287 & 0.4304 & 0.4324 & 0.4327 & 0.4283 & 0.4242 & 0.4215 & 0.4194 & 0.3979\\
20 & 20 / 40 & 0.4245 & 0.4304 & 0.4349 & 0.4394 & 0.4464 & 0.4461 & 0.4431 & 0.4403 & 0.4369 & 0.4178\\
30 & 30 / 60 & 0.4250 & 0.4310 & 0.4360 & 0.4414 & 0.4487 & \tablebest{0.4513} & \underline{0.4511} & 0.4492 & 0.4451 & 0.4269\\
\bottomrule
\end{tabular*}
\caption{Full on AudioCaps validation. NFE gives velocity evaluations without / with guidance.}
\label{tab:sampling}
\end{table*}

\begin{table*}[!t]
\centering\footnotesize
\setlength{\tabcolsep}{3pt}
\begin{tabular*}{\textwidth}{@{\extracolsep{\fill}}ll*{8}{r}@{}}
\toprule
\multirow{2}{*}{Type} & \multirow{2}{*}{System} & \multicolumn{2}{c}{AudioCaps} & \multicolumn{2}{c}{Clotho} & \multicolumn{2}{c}{ESC-50} & \multicolumn{2}{c}{MusicCaps}\\
\cmidrule(lr){3-4}\cmidrule(lr){5-6}\cmidrule(lr){7-8}\cmidrule(l){9-10}
 & & SDR & SI-SDR & SDR & SI-SDR & SDR & SI-SDR & SDR & SI-SDR\\
\midrule
\multirow{4}{*}{Discriminative} & AudioSep \citep{audiosep} & \underline{8.08} & \underline{7.04} & \underline{6.92} & \underline{5.20} & \underline{9.61} & \underline{8.19} & \tablebest{5.28} & \tablebest{3.47}\\
 & CLAPSep \citep{clapsep} & \tablebest{9.49} & \tablebest{8.47} & \tablebest{8.35} & \tablebest{6.52} & \tablebest{11.44} & \tablebest{10.27} & \underline{4.37} & \underline{1.56}\\
 & OmniSep \citep{omnisep} & 3.42 & 0.62 & 2.98 & $-$2.25 & 3.86 & $-$1.76 & 1.38 & $-$1.46\\
 & MARS-Sep \citep{marssep} & 3.41 & 0.53 & 2.96 & $-$2.47 & 3.46 & $-$2.49 & 1.27 & $-$4.07\\
\midrule
\midrule
\multirow{7}{*}[-3pt]{Generative} & FlowSep \citep{flowsep} & $-$3.50 & $-$36.73 & $-$2.80 & $-$39.87 & $-$3.68 & $-$36.58 & $-$2.24 & $-$36.59\\
 & SAM Audio \citep{samaudio} & 1.37 & $-$11.46 & 1.37 & $-$12.01 & 1.63 & $-$23.58 & 1.51 & $-$8.35\\
 \cmidrule(l){2-10}
& AESep (R0) & 0.95 & $-$6.23 & 0.69 & $-$9.10 & 0.19 & $-$12.34 & 1.98 & $-$2.17\\
& SSLSep (BEATs) & $-$2.99 & $-$34.56 & $-$2.97 & $-$38.34 & $-$3.44 & $-$34.40 & $-$2.85 & $-$33.48\\
& SSLSep (Dasheng) & $-$3.02 & $-$35.34 & $-$3.06 & $-$37.23 & $-$1.69 & $-$35.07 & $-$3.13 & $-$33.97\\
\addlinespace[1.5pt]
& RAESep (Full) & 0.83 & $-$5.91 & 0.48 & $-$8.29 & $-$0.26 & $-$10.71 & 1.90 & $-$1.57\\
& \quad-~\textit{w/ CFG} & 0.89 & $-$5.81 & 0.55 & $-$9.52 & $-$0.07 & $-$10.30 & 1.99 & $-$1.60\\
\bottomrule
\end{tabular*}
\caption{Waveform fidelity (dB) on the four test sets with isolated targets.}
\label{tab:test_sdr}
\end{table*}

\subsection{Text Conditioning}
\label{app:conditions}

We disable one text stream at a time in the same Full checkpoint. Disabling CLAP removes both its tokens and pooled embedding. We use ten unguided steps on 495 AudioCaps validation mixtures with fixed queries and initial noise. Table~\ref{tab:conditions} shows that using both streams yields the highest overall SAJ, A-A and A-T. Removing CLAP reduces A-A and A-T more than removing T5.

\subsection{Guidance and Sampling Budget}
\label{app:sampling}

We study the trade-off between quality and cost~\citep{aiflow1,shao2025ai} across 50 settings for Full, fixing the validation mixtures, queries, and noise as in Table~\ref{tab:conditions}. We choose ten Euler steps at $w=5$ (Table~\ref{tab:sampling}). At this step count, $w=5$ maximizes A-T, while $w=15$ improves overall SAJ but lowers both CLAP scores. At equal cost, our setting improves A-T and overall SAJ over twenty unguided steps, with similar A-A. Thirty steps at $w=5$ maximize A-A but triple the cost and lower overall SAJ.

\begin{figure*}[!t]
 \centering
 \includegraphics[width=\textwidth]{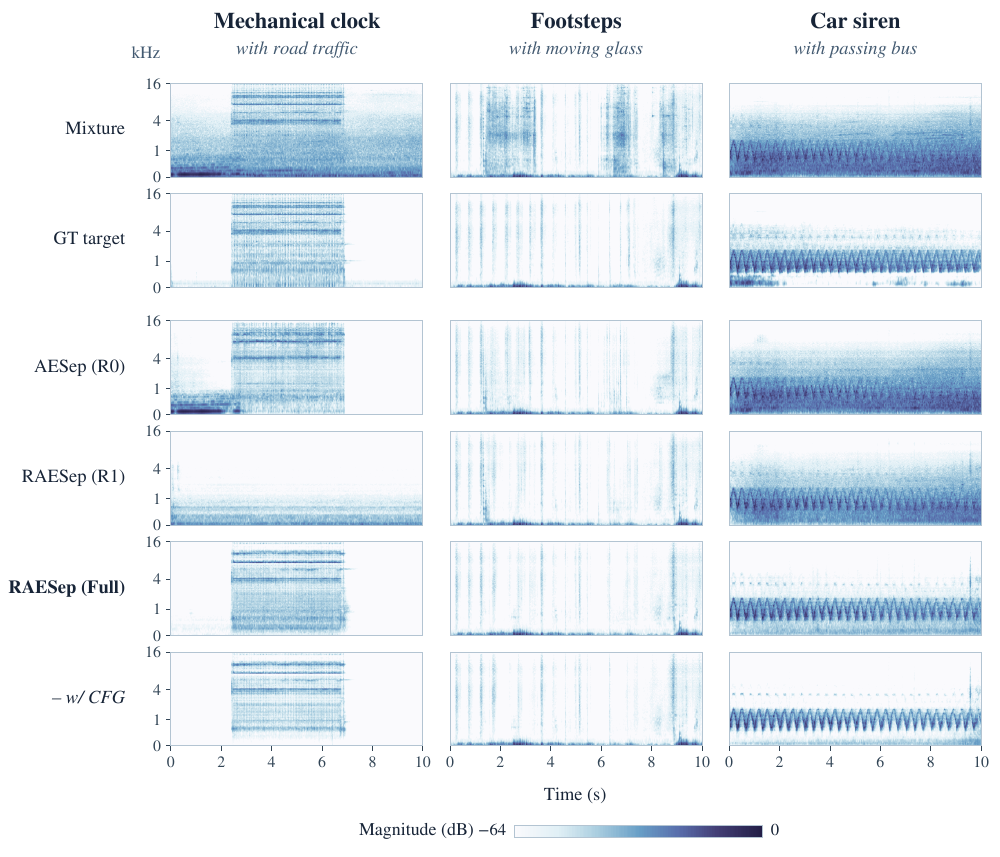}
 \caption{Clotho test mixtures at 0~dB. Each column uses a common dB scale relative to the mixture peak.}
 \label{fig:examples}
\end{figure*}

\subsection{Waveform Fidelity}
\label{app:sdr}

To compare with the perceptual scores in Table~\ref{tab:main_results}, we rerun inference with the same mixtures and seeds. We resample all outputs and references to 16~kHz. For SDR, we retain the target gain used during mixing~\citep{audiosep}. For SI-SDR, we center both signals and rescale the reference to minimize the squared error against the estimate~\citep{leroux2019sdr}. Table~\ref{tab:test_sdr} reports mean scores over recordings. Generative systems generally underperform discriminative systems on both metrics, with negative mean SI-SDR on all four test sets. However, this gap does not necessarily reflect perceptual quality, as SDR-based metrics emphasize sample-level reconstruction accuracy and correlate weakly with human judgments~\citep{judge}.

\makeatletter
\if@firstcolumn\else\newpage\fi
\makeatother
\section{Qualitative Analysis}
\label{app:examples}

\subsection{Extraction on Clotho}

Figure~\ref{fig:examples} shows STFT magnitudes on a Mel scale. We use a 32~ms Hann window and a 5~ms hop. The first three estimates use the same separator architecture and inference budget. The last row adds guidance at $w=5$. For the mechanical clock, R0 retains low-frequency traffic noise before the onset. R1 attenuates the clock, while Full preserves the narrow bands between 2.5 and 7~s.

\begin{figure*}[!t]
 \centering
 \includegraphics[width=\textwidth]{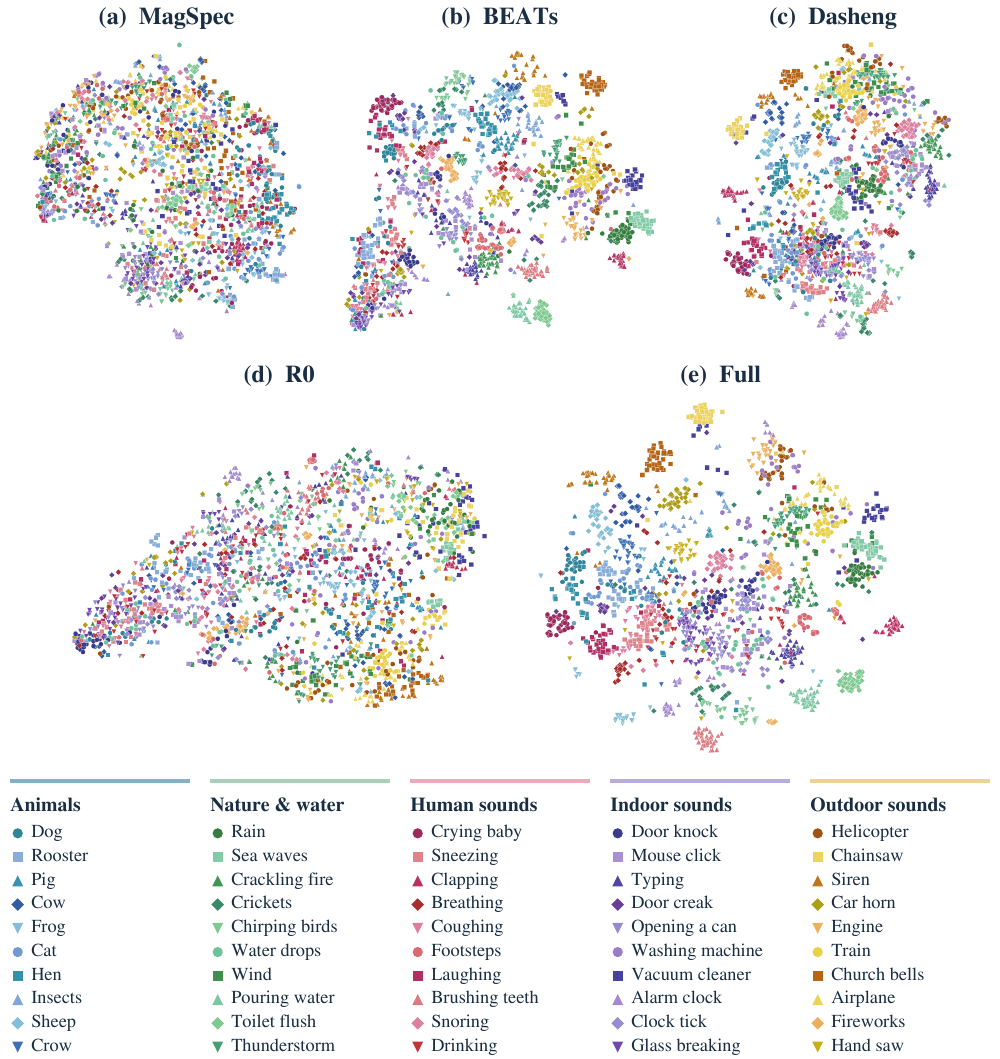}
 \caption{t-SNE projections of 2,000 ESC-50 recordings. Colors and symbols indicate sound categories.}
 \label{fig:esc50}
\end{figure*}

\newpage
For the footsteps, both sources produce short broadband bursts. Even without guidance, Full preserves the changing intervals between steps and suppresses much of the intervening energy. For the siren, guidance suppresses the passing bus and makes the rising and falling pitch contour clearer. The low-frequency onset remains weak.

\newpage
\subsection{Category Structure on ESC-50}
\label{app:esc50}

To complement the window-level analysis in D1, we examine how entire recordings cluster~\citep{lu2024survey} in Figure~\ref{fig:esc50}. We use all five folds of ESC-50~\citep{esc50}, with 40 five-second clips per class. We average raw tokens over a full block for each clip.

\newpage
We fit t-SNE~\citep{tsne} separately for each representation using cosine distance, perplexity 30, and the same random initialization. Labels determine only marker colors and shapes. Rain and sea waves overlap in R0 but form distinct neighboring groups in Full and BEATs.
\end{document}